\documentclass[conference]{IEEEtran}
\IEEEoverridecommandlockouts

\usepackage{cite}
\usepackage{amsmath,amssymb,amsfonts}
\usepackage{graphicx}
\usepackage{array}
\usepackage{booktabs}
\usepackage{pifont}
\usepackage{textcomp}
\usepackage{xcolor}
\usepackage{placeins}
\usepackage[colorlinks=true,linkcolor=blue,citecolor=blue,urlcolor=blue]{hyperref}
\usepackage{xurl}

\newif\ifHIGHLIGHT
\HIGHLIGHTfalse          
\ifHIGHLIGHT
  \newcommand{\rev}[1]{\textcolor{blue}{#1}}
  \newenvironment{revblock}{\color{blue}}{}
\else
  \newcommand{\rev}[1]{#1}
  \newenvironment{revblock}{}{}
\fi

\newtheorem{definition}{Definition}
\newtheorem{proposition}{Proposition}
\newcounter{claimcounter}

\begin{document}

\title{ACAT: Adaptive Cryptography with Audit Trails for Secure Unmanned Aerial Vehicle Communication}

\author{
\IEEEauthorblockN{Shweta Sharma}
\IEEEauthorblockA{\textit{Center of AI and Robotics (CAIR)}\\
  \textit{IIT Mandi}, Mandi, H.P., India\\
  s24044@students.iitmandi.ac.in}
\and
\IEEEauthorblockN{Balachandra Pulavarthi}
\IEEEauthorblockA{\textit{Center of AI and Robotics (CAIR)}\\
  \textit{IIT Mandi}, Mandi, H.P., India\\
  ptd2318@students.iitmandi.ac.in}
\and
\IEEEauthorblockN{Challapalli Sri Sathya Dileep}
\IEEEauthorblockA{\textit{Center of AI and Robotics (CAIR)}\\
  \textit{IIT Mandi}, Mandi, H.P., India\\
  s25063@students.iitmandi.ac.in}
\and
\IEEEauthorblockN{Amit Shukla}
\IEEEauthorblockA{\textit{Center of AI and Robotics (CAIR)}\\
  \textit{IIT Mandi}, Mandi, H.P., India\\
  amitshukla@iitmandi.ac.in}
}

\maketitle

\begin{abstract}
Unmanned Aerial Vehicle (UAV) mission links rekey on a fixed schedule, whether the
link is quiet or under attack. Driving key rotation from telemetry fixes this, but
the decision policy then becomes a target in its own right. ACAT is a prototype
adaptive key manager that keeps the two apart. A deterministic projection
owns the mandatory actions (rekeying, replay handling). A LinUCB contextual
bandit chooses only among the actions leaves open, and it never touches key
material. The cryptographic core uses HKDF-derived
epoch keys, AES-256-GCM-SIV, Bloom-filter replay screening and a one-way
per-record audit-key ladder; its security arguments are stated as explicit games.
Over seven seeded scenarios the constraint layer alone used 172 epoch rotations
where always-rekey used 1{,}360, and none on benign cruise. On eight
gradual-anomaly scenarios, constraints alone answered three of six attacks with no
false positives; LinUCB answered all six at a cost of 107 false-positive actions.
With weights frozen, a held-out regeneration keeps the same ordering (five of six
against one). Detection stays at six of six across a 90-configuration sensitivity
sweep. A closed-loop adversary that keeps telemetry below every hard threshold
leaves risk unanswered on $137.5$ of 150 decisions under constraints alone and on
none with the bandit. On a Jetson Orin Nano to laptop link within one
pre-shared-key epoch, all 115 tag-corrupted frames were rejected, no clean frame
was lost, median per-frame cost was 1.2~ms, and all four audit logs verified
offline. None of the cryptographic guarantees rest on the learned component.
\end{abstract}


\section{Introduction}
\label{sec:intro}

\begin{figure}[!tbp]
\centering
\includegraphics[width=\columnwidth]{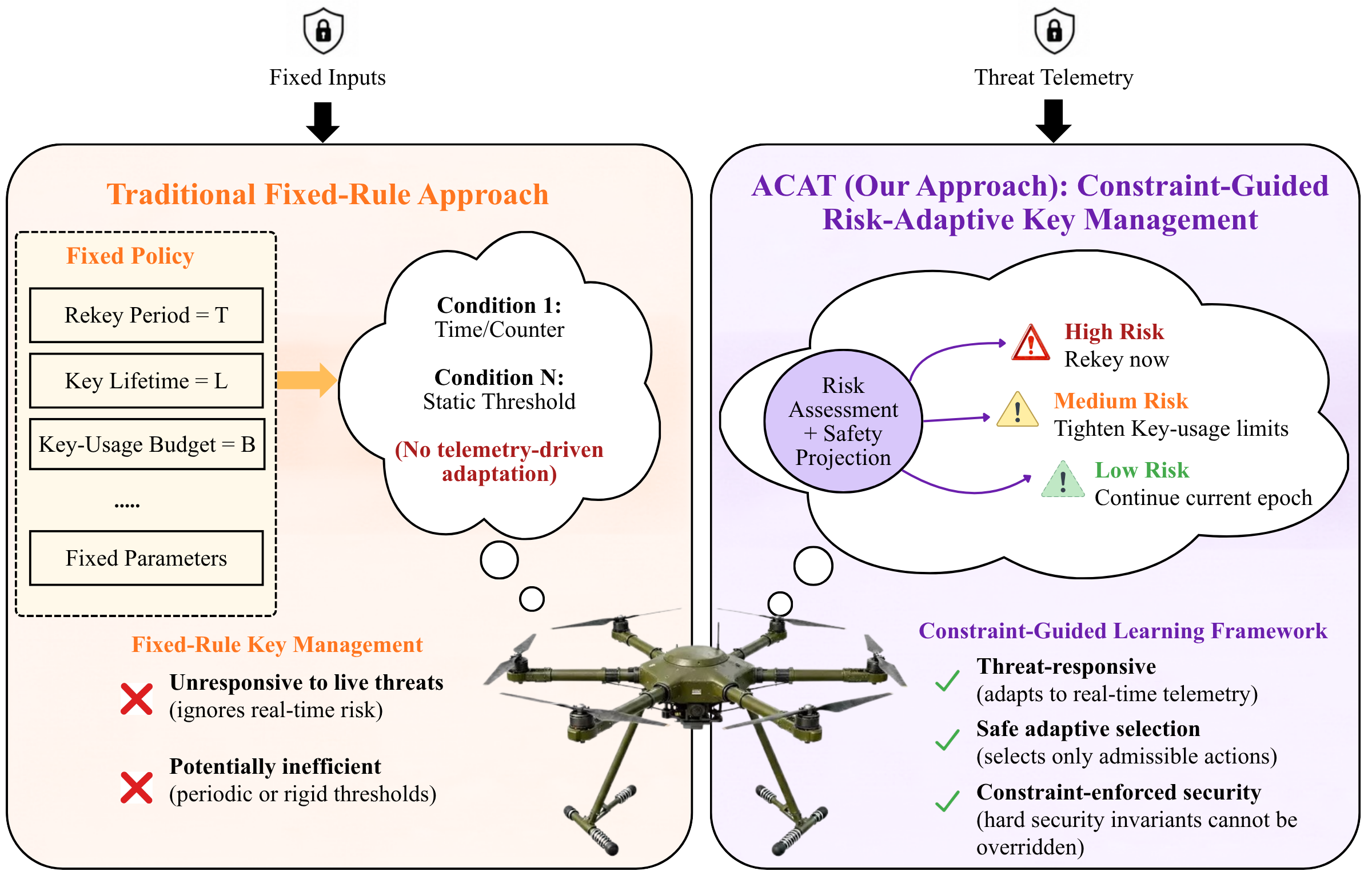}
\caption{Static key-management policies versus ACAT. Static schemes rotate keys on
fixed time, counter, lifetime or nonce-budget rules. ACAT estimates risk from live
telemetry and selects an admissible security action, while hard constraints
retain the mandatory cryptographic safety actions.}
\label{fig:intro_acat}
\end{figure}

UAVs on mission-critical tasks depend on protected communication with a ground
control station (GCS). If a traffic key leaks, everything sent under it is
exposed. Rekeying cannot undo that, but it limits how much traffic any one epoch
covers. The timing is a trade-off. Rotate too slowly and a possibly exposed key
stays in use; rotate too often and a small platform pays in bandwidth, computation
and energy.

TLS~1.3~\cite{tls13} and DTLS~1.3~\cite{dtls13} provide traffic-key updates, and
key-management guidance ties key-usage periods to the operating environment and
data volume~\cite{nistkm}. In practice rekeying follows fixed limits, and a fixed
schedule cannot tell a quiet mission from one showing authentication failures,
replay attempts or negotiation anomalies. Letting rekeying react to those signals
is attractive, but a learned decision policy is itself an attack surface. An
adversary who shapes its input telemetry can hold signals just below a trigger to
delay rekeying, or force needless rotations to load the platform~\cite{advids}.
The design question is how to make rekeying react to threats without handing
mandatory cryptographic actions to a learner that can be manipulated.

ACAT (Fig.~\ref{fig:intro_acat}) settles this in the architecture. A deterministic
constraint projection $\Pi_F$, where $F$ is the set of hard cryptographic and
protocol safety constraints, prescribes the action whenever any constraint in $F$
fires. Inside the admissible set that remains, a LinUCB contextual
bandit~\cite{linucb} picks the action, including whether to defer an optional
rekey. The learner never reads key material and cannot override a mandatory
rekey, replay-handling, key-budget or negotiation-safety decision. The prototype
combines HMAC-based key derivation (HKDF)~\cite{hkdf}, AES-256-GCM-SIV for
nonce-misuse resistance~\cite{gcmsiv}, replay filtering, downgrade detection, and
a one-way per-record audit-key ladder that keeps earlier records tamper-evident
after a compromise, under a stated verifier model~\cite{bellareyee}.

The contributions are:
\begin{itemize}
    \item An architecture in which deterministic safety constraints decide the
    mandatory security actions and a contextual bandit acts only within the
    admissible action set.

    \item A prototype that joins epoch-key evolution, authenticated encryption
    with associated data (AEAD), replay filtering, downgrade detection and a
    per-record audit-key ladder for tamper-evident logging.

    \item \rev{Security games for policy-influenced multi-epoch AEAD and for
    audit forward integrity, with proof sketches.} Confidentiality, integrity
    and forward integrity rest on the cryptographic core and the verifier model,
    not on the learned policy.

    \item A seeded simulation study comparing constraint-only, LinUCB-enabled,
    fixed-periodic and always-rekey policies on hard-threshold and gradual-anomaly
    scenarios. \rev{It includes a closed-form analysis of the reward, a
    sensitivity sweep over risk weights, reward constants, trigger and
    exploration coefficient, a held-out regeneration, and closed-loop
    sub-threshold adversaries.} A two-machine functional test covers
    single-epoch authenticated transmission, corrupted-frame rejection,
    on-device policy execution and offline audit verification; cross-machine
    rekeying and live key agreement are out of scope.
\end{itemize}

\section{Related Work}
\label{sec:related}

TLS~1.3~\cite{tls13} and DTLS~1.3~\cite{dtls13} specify \emph{how} traffic keys
are updated but leave \emph{when} to the application. IKEv2 with
MOBIKE~\cite{mobike} adapts to changes in network topology, not to attack evidence
on a fixed link. Key-management guidance bounds exposure with predetermined time,
record or byte budgets~\cite{nistkm}; none of these decides whether live link
behavior calls for an earlier action. ACAT sits at the application level and is
meant to run alongside TLS, DTLS or IKE.

Bellare and Yee~\cite{bellareyee} showed that evolving authentication keys protect
earlier audit records against later compromise, provided superseded states are
erased. ACAT follows this with a per-record audit-key ladder. Syslog~\cite{syslog}
has no forward integrity against a compromised logger. Merkle
commitments~\cite{merkle} give compact anchors but cannot stop a compromised
endpoint from deleting an unanchored tail. MLS~\cite{mls} evolves epoch keys for
\emph{group} messaging, and TESLA~\cite{tesla} authenticates broadcast sources by
delayed key disclosure; neither addresses a two-party link with a coupled audit
log.

LinUCB~\cite{linucb} trades estimated reward against upper-confidence
exploration, and learned adaptation has been used for video streaming and
wireless resource allocation~\cite{pensieve,wirelessbandit}. Such decisions can
be attacked through manipulated observations and rewards~\cite{advids}. Safe
reinforcement learning projects learned actions so that stated safety conditions
hold~\cite{saferl}. ACAT applies that pattern to key management, using standard
primitives: HKDF~\cite{hkdf}, AES-GCM/GCM-SIV~\cite{gcm,gcmsiv},
SHA-256/HMAC~\cite{sha,hmac}, Bloom filters~\cite{bloom} and CUSUM~\cite{cusum}.
What is new is the way a deterministic constraint projection ties them together.

\section{Methodology}
\label{sec:method}

\begin{figure}[!tbp]
\centering
\includegraphics[width=\columnwidth]{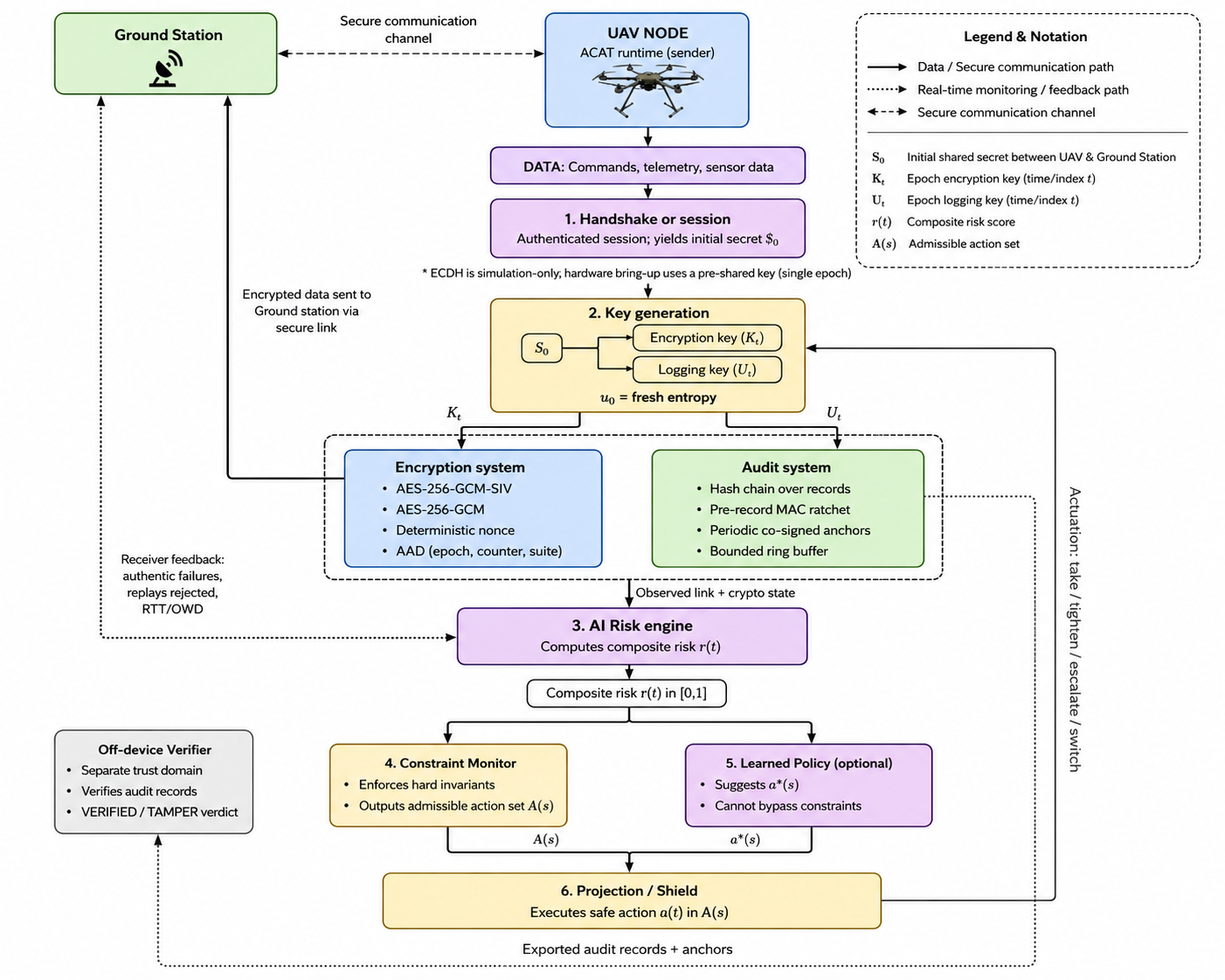}
\caption{ACAT architecture. The cryptographic core protects UAV telemetry with
independent encryption and audit-log keys; the risk engine selects a candidate
action from live telemetry; the safety projection $\Pi_F$ enforces hard
constraints before any action affects epoch state.}
\label{fig:arch}
\end{figure}

ACAT combines an AEAD data path, key evolution, replay screening and an auditable
event log with a risk-adaptive policy. The policy reads non-secret metrics and
proposes an action. It never sees plaintext, keys, nonce state or the fresh
randomness $R_t$, and every proposal passes through $\Pi_F$ before it can change
cryptographic state (Fig.~\ref{fig:arch}). \rev{Subscript $t$ indexes key epochs,
$j$ audit records within an epoch, and $n$ policy decisions; in simulation each
decision accompanies one encrypted record.}

\subsection{Threat Model and Scope}
\label{sec:threat}

The link faces a Dolev-Yao adversary~\cite{dolevyao} that can observe, delay, drop,
inject, modify and replay packets. We assume the initial session secret is
provisioned by an authenticated external mechanism. The prototype includes a
single-host P-256 elliptic-curve Diffie-Hellman (ECDH) test with signed
transcripts, which is not a deployed remote identity system or public-key
infrastructure. In the two-machine test, both endpoints start from the same
out-of-band pre-shared secret, and only the protected single-epoch data path is
exercised.

The attacker may also read device state after a compromise. The audit claim
therefore assumes the verifier is a separate trust domain that received each
epoch's initial audit-ladder state before the device advanced and erased it.
Zeroization is best-effort in Python and not hardware-backed. Side channels,
verifier compromise, group key agreement, post-quantum key establishment, trusted
time and cross-machine rekey synchronization are outside the validated scope.

\subsection{Cryptographic Core}
\label{sec:crypto}

\subsubsection{Key Derivation and Evolution}

Let $M_t\in\{0,1\}^{256}$ be the master secret of epoch $t$ and $s$ the 256-bit
session salt. With $\mathrm{HKDF}(\mathit{ikm},s,\mathit{info})$ the
extract-then-expand function of~\cite{hkdf} over SHA-256, ACAT derives an
encryption key $K_t$ and an anchor-authentication key $A_t$ under
domain-separated labels:
\begin{align}
K_t &= \mathrm{HKDF}(M_t, s, \texttt{ACAT-enc-v1}),
\label{eq:key-derive-enc}\\
A_t &= \mathrm{HKDF}(M_t, s, \texttt{ACAT-anchor-v1}).
\label{eq:key-derive-anchor}
\end{align}
When $\Pi_F$ admits an epoch-changing action, the core evolves the master secret:
\begin{equation}
M_{t+1}=\mathrm{HKDF}\big(M_t\,\|\,H(c_t)\,\|\,R_t,\;s,\;\texttt{ACAT-evolve-v1}\big),
\label{eq:key-evolve}
\end{equation}
where $H$ is SHA-256~\cite{sha}, $c_t$ is the canonical encoding of the admitted
decision record that triggered the transition, and $R_t\in\{0,1\}^{256}$ is fresh
operating-system randomness drawn inside the core. The policy affects $c_t$ only
through its proposal and can neither supply nor observe $R_t$. The core then
increments the epoch, resets per-epoch counters and budgets, derives the new keys
and erases the old key buffers.

\subsubsection{Authenticated Encryption and Nonce Discipline}

Records are encrypted with AES-256-GCM-SIV when the library provides it, and with
AES-256-GCM otherwise~\cite{gcmsiv,gcm}. For record $i$ in epoch $t$ the 96-bit
nonce is
\begin{equation}
N_{t,i}=\operatorname{enc}_{32}(t)\,\|\,\operatorname{enc}_{64}(i),
\label{eq:nonce}
\end{equation}
where $\operatorname{enc}_w$ is the big-endian $w$-bit encoding and $i$ a strictly
increasing per-epoch counter. For plaintext $P_{t,i}$ and associated data
$\mathrm{AD}_{t,i}$ (authenticated, not encrypted),
\begin{equation}
(C_{t,i},T_{t,i})=\mathrm{AEAD.Enc}(K_t,N_{t,i},P_{t,i},\mathrm{AD}_{t,i}),
\label{eq:aead}
\end{equation}
with ciphertext $C_{t,i}$ and 128-bit tag $T_{t,i}$. Under GCM-SIV a repeated
nonce leaks only whether the same (plaintext, associated-data) pair was repeated;
under the GCM fallback the counter discipline is the only protection. Each key
is limited to $B_{\max}=2\times10^9$ plaintext bytes and $K_{\max}=10^6$ records,
after which the core refuses to encrypt. \textsc{Tighten-Budgets} halves both
effective limits $B^{\mathrm{eff}}_t, K^{\mathrm{eff}}_t$ for the current epoch,
which brings the next rotation forward.

\subsubsection{Forward-Secure Audit Log and Anchors}
\label{sec:audit}

For each epoch $t$ the core samples an independent seed
$u_{t,0}\leftarrow\{0,1\}^{256}$, not derived from $M_t$, and sends it to the
verifier before the epoch's first audit record. \rev{For the $j$-th record of epoch
$t$ with canonical content $\mathcal{R}_{t,j}$ (excluding its own digest and tag),
and with $q^{-}$ the digest of the preceding record in log order ($0^{256}$ for the
first record of the session),}
\begin{align}
q_{t,j} &= H(q^{-}\,\|\,\operatorname{encode}(\mathcal{R}_{t,j})),
\label{eq:audit-digest}\\
k_{t,j} &= \mathrm{HMAC}_{u_{t,j}}(\texttt{ACAT-ladder-mac-key-v1}),
\label{eq:audit-key}\\
\tau_{t,j} &= \operatorname{Trunc}_{128}(\mathrm{HMAC}_{k_{t,j}}(q_{t,j})),
\label{eq:audit-tag}\\
u_{t,j+1} &= H(u_{t,j}\,\|\,\texttt{ACAT-ladder-step-v1}),
\label{eq:audit-ladder}
\end{align}
where $q_{t,j}$ is the running hash-chain digest and $\tau_{t,j}$ the stored
128-bit tag. The device overwrites $u_{t,j}$ after each record. The digest chain
therefore runs unbroken across rekeys, while the ladder restarts from a fresh
seed each epoch. Every 50 records ACAT computes a Merkle root over the new digests
and authenticates it with $A_t$. That root bounds deletion of the unanchored tail
only if it is retained remotely.

\subsubsection{Replay Screening}

Before decryption the receiver checks the pair $(t,N_{t,i})$ against Bloom
filters~\cite{bloom} for the current and previous epochs. Each filter is sized for
$n_{\max}=50{,}000$ insertions at a target false-positive rate
$p_{\mathrm{fp}}\leq10^{-6}$, which gives $m_{\mathrm{bf}}=1{,}452{,}138$ bits and
$k_{\mathrm{bf}}=20$ hash positions. After $n_{\mathrm{ins}}$ insertions the
standard estimate is
\begin{equation}
p_{\mathrm{fp}}\approx\big(1-e^{-k_{\mathrm{bf}}n_{\mathrm{ins}}/m_{\mathrm{bf}}}\big)^{k_{\mathrm{bf}}},
\label{eq:bloom-fpr}
\end{equation}
which stays below $10^{-6}$ for $n_{\mathrm{ins}}\le n_{\max}$. The filter has no
false negatives, and $10^{-6}$ is a sizing target rather than a guarantee.
Packets from older epochs fail AEAD verification because their key has been
erased.

\subsection{Constraint-Projected Adaptive Policy}
\label{sec:policy}

\subsubsection{Telemetry, Risk Score and Context}

At decision $n$ ACAT reads a raw metric vector $m_n$ from the AEAD data path, the
replay filter and the transport layer. Ten components $z_r(m_n)\in[0,1]$
(Table~\ref{tab:risk}) give the composite risk
\begin{equation}
\sigma_n = \frac{\sum_{r=1}^{10} w_r\, z_r(m_n)}{\sum_{r=1}^{10} w_r},
\label{eq:risk}
\end{equation}
where $\beta_n,\kappa_n$ are the bytes and records under the current key, $h_n$
the handshake-retry count and $\lambda_n$ the loss-burst fraction. A one-sided
CUSUM on the MAC-failure rate and an EWMA chart on round-trip-time (RTT)
variance~\cite{cusum}, parameterized in Table~\ref{tab:hyper}, add $0.12$ and
$0.10$ to $\sigma_n$ when they alarm; the result is clipped to $[0,1]$.
\rev{The budget fraction
$b_n=\max(\beta_n/B^{\mathrm{eff}}_t,\;\kappa_n/K^{\mathrm{eff}}_t)\in[0,1]$
feeds constraints C1 and C7.} The bandit uses an 11-dimensional context, clipped
componentwise to $[0,1]$:
\begin{equation}
\begin{split}
\mathbf{x}_n=\big[\,&\rho_{\mathrm{mac}},\; \nu_{\mathrm{rtt}},\; \max(g-1,0),\; 1-\rho_{\mathrm{rf}},\; b_n,\; \sigma_n,\\
&\textstyle\min(\frac{f_{\mathrm{auth}}}{10},1),\; \min(\frac{n_{\mathrm{rep}}}{5},1),\; \mathbb{1}_{\mathrm{dg}},\; \mathbb{1}_{\mathrm{sil}},\; \mathbb{1}_{\mathrm{lfv}}\,\big]^{\top}
\end{split}
\label{eq:context}
\end{equation}
where $\rho_{\mathrm{mac}}$ is the MAC-failure rate, $\nu_{\mathrm{rtt}}$ the
key-exchange RTT variance, $g$ the nonce-gap ratio, $\rho_{\mathrm{rf}}$ the RF
link quality, and $f_{\mathrm{auth}}$ and $n_{\mathrm{rep}}$ the cumulative
authentication-failure and replay-attempt counts. The indicators mark a
downgrade attempt, a suite-identifier mismatch and link-frame identity drift.

\subsubsection{LinUCB Action Selection and Reward}

The action set $\mathcal{U}$ has six elements: \textsc{No-Op},
\textsc{Tighten-Budgets}, \textsc{Switch-Mode}, \textsc{Increase-Padding},
\textsc{Rekey-Now} and \textsc{Escalate-Handshake}. Each arm keeps a design matrix
$\mathbf{V}_a\in\mathbb{R}^{11\times11}$ initialized to $\mathbf{I}$, a response
vector $\mathbf{y}_a$ initialized to $\mathbf{0}$, and the estimate
$\hat{\boldsymbol{\theta}}_a=\mathbf{V}_a^{-1}\mathbf{y}_a$. LinUCB proposes
\begin{equation}
a_n=\arg\max_{a\in\mathcal{U}}
\Big(\hat{\boldsymbol{\theta}}_a^\top\mathbf{x}_n+
\alpha\sqrt{\mathbf{x}_n^\top \mathbf{V}_a^{-1}\mathbf{x}_n}\Big).
\label{eq:linucb}
\end{equation}
The update goes to the \emph{admitted} action $a_n^\star=\Pi_F(a_n)$:
$\mathbf{V}_{a^\star}\leftarrow\mathbf{V}_{a^\star}+\mathbf{x}_n\mathbf{x}_n^\top$,
$\mathbf{y}_{a^\star}\leftarrow\mathbf{y}_{a^\star}+r_n\mathbf{x}_n$. This is an
off-policy variant of~\cite{linucb} without importance correction, so its regret
guarantee does not carry over. It also means an adversary who trips a constraint
injects training signal; Sec.~\ref{sec:adv} does not test that channel. The
reward is
\begin{equation}
r_n=-\sigma_n-\big[0.2+0.05(1-e_n)\big]\ell(a_n^\star)+B(a_n^\star,\sigma_n),
\label{eq:reward}
\end{equation}
where $\ell(\cdot)\in[0,0.3]$ is the per-action latency proxy of
Table~\ref{tab:hyper} and $e_n\in[0,1]$ the normalized energy headroom. Let
$E(a)=1$ iff $a\in\{\textsc{Rekey-Now},\textsc{Escalate-Handshake}\}$. The shaping
term is
\begin{equation}
\begin{split}
B(a,\sigma)=\;&0.35\,\mathbb{1}[E(a)\wedge\sigma>0.6]\\
             &-0.20\,\mathbb{1}[E(a)\wedge\sigma<0.3]\\
             &+0.10\,\mathbb{1}[\neg E(a)\wedge\sigma<0.3]\\
             &-0.30\,\mathbb{1}[\neg E(a)\wedge\sigma>0.7]\\
             &+0.05\,\mathbb{1}[a=\textsc{Increase-Padding}\\[-2pt]
             &\hspace{34pt}\wedge\;0.35<\sigma<0.7].
\end{split}
\label{eq:shaping}
\end{equation}
The five indicators are pairwise exclusive.

\rev{\textbf{Arm preference implied by the reward.} The term $-\sigma_n$ is
computed before the action and is the same for every arm, so it cannot favor one
arm over another. Preference is set entirely by}
\begin{equation}
\Delta(a,\sigma)=B(a,\sigma)-\big[0.2+0.05(1-e)\big]\ell(a).
\label{eq:delta}
\end{equation}
\rev{Below $\sigma=0.3$ the four arms outside $E$ score $0.088$ to $0.100$ and the
two arms in $E$ score $-0.28$ to $-0.23$. For $0.35<\sigma\le0.6$ padding leads
at about $0.04$, and for $0.6<\sigma<0.7$ \textsc{Rekey-Now} leads at $0.31$ to
$0.32$. Outside $[0.3,0.6]$ the best arm in $E$ and the best arm outside it are
therefore at least $0.27$ apart, but at low risk the four arms outside $E$ lie
within $0.0125$ of one another. The confidence width in~\eqref{eq:linucb} shrinks
roughly as $\alpha/\sqrt{N_a}$ after $N_a$ pulls, so separating a gap $\Delta$
takes on the order of $(\alpha/\Delta)^2$ pulls. For \textsc{Tighten-Budgets}
against \textsc{No-Op} at $\alpha=0.5$ that is about $1.6\times10^4$, far more
than a 140--220-decision episode provides. This is a heuristic estimate, not a
regret bound, but it predicts where the false positives of
Sec.~\ref{sec:gradual-campaign} fall and why they shrink with $\alpha$
(Sec.~\ref{sec:sens}).} Selection inverts one $11\times11$ matrix per arm, at cost
$O(|\mathcal{U}|d^3)$ with $d=11$.

\begin{table}[!tbp]
\caption{Composite-risk components $z_r(m_n)$ and weights $w_r$}
\label{tab:risk}
\centering
\footnotesize
\setlength{\tabcolsep}{3pt}
\renewcommand{\arraystretch}{1.05}
\begin{tabular}{@{}clc@{}}
\hline
$r$ & \textbf{Component} $z_r(m_n)$ & $w_r$\\
\hline
1  & $\min(10\,\rho_{\mathrm{mac}},1)$, MAC-failure rate & 0.25\\
2  & $\mathrm{clip}(g-1,0,1)$, nonce-gap ratio & 0.12\\
3  & $\min(\beta_n/B_{\max},1)$, key age in bytes & 0.12\\
4  & $\min(\kappa_n/K_{\max},1)$, key age in records & 0.12\\
5  & $1-\mathrm{clip}(\rho_{\mathrm{rf}},0,1)$, inverted RF quality & 0.08\\
6  & $\min(f_{\mathrm{auth}}/10,1)$, authentication failures & 0.12\\
7  & $\min(h_n/5,1)$, handshake retries & 0.05\\
8  & $\mathbb{1}_{\mathrm{sil}}$, suite-identifier mismatch & 0.05\\
9  & $\min(\lambda_n,1)$, air-to-ground loss burst & 0.03\\
10 & $\mathbb{1}_{\mathrm{lfv}}$, link-frame identity drift & 0.06\\
\hline
\end{tabular}
\end{table}

\begin{table}[!tbp]
\caption{ACAT hyperparameters}
\label{tab:hyper}
\centering
\footnotesize
\setlength{\tabcolsep}{3pt}
\renewcommand{\arraystretch}{1.05}
\begin{tabular}{@{}p{0.58\columnwidth} p{0.36\columnwidth}@{}}
\hline
\textbf{Parameter} & \textbf{Value}\\
\hline
Exploration $\alpha$; context dimension $d$ & $0.5$; $11$\\
$\ell$: no-op / tighten / pad & $0$ / $0.02$ / $0.03$\\
\quad switch / rekey / escalate & $0.05$ / $0.15$ / $0.30$\\
C2 composite-risk trigger $\tau$ & $0.70$\\
\rev{CUSUM on $\rho_{\mathrm{mac}}$: ref., scale, slack, threshold} & \rev{$0$, $0.03$, $0.5$, $3.0$}\\
\rev{EWMA on $\nu_{\mathrm{rtt}}$: ref., scale, $\lambda$, limit} & \rev{$0.02$, $0.03$, $0.2$, $3$ s.d.}\\
Per-key limits $B_{\max}$ / $K_{\max}$ & $2\times10^{9}$ B / $10^{6}$\\
Budget-tighten factor; C7 / C1 triggers & $0.5$; $80\%$ / $95\%$\\
Bloom $p_{\mathrm{fp}}$; $m_{\mathrm{bf}}$; $k_{\mathrm{bf}}$; $n_{\max}$ & $10^{-6}$; $1{,}452{,}138$; $20$; $5{\times}10^{4}$\\
Padding bucket; Merkle interval & $256$\,B; $50$ records\\
Rekey dwell guard (C8); fixed-periodic interval & $3$; \rev{$25$ decisions}\\
\hline
\end{tabular}
\end{table}

\begin{table}[!tbp]
\caption{Constraint projection $\Pi_F$, checked top to bottom}
\label{tab:constraints}
\centering
\footnotesize
\setlength{\tabcolsep}{3pt}
\renewcommand{\arraystretch}{1.05}
\begin{tabular}{@{}c p{0.50\columnwidth} p{0.28\columnwidth}@{}}
\hline
\textbf{ID} & \textbf{Trigger} & \textbf{Admitted action}\\
\hline
C5b & Downgrade attempt or transcript anomaly & Escalate handshake\\
C1 & $b_n\geq0.95$ & Rekey now\\
C3 & $\rho_{\mathrm{mac}}>0.15$ & Rekey now\\
C4 & $f_{\mathrm{auth}}\geq10$ & Rekey now\\
C5 & $n_{\mathrm{rep}}\geq3$ & Rekey now\\
C6 & $h_n\geq3$ & Escalate handshake\\
C9 & Suite mismatch or identity drift & Rekey now\\
C2 & $\sigma_n\geq\tau$ & Rekey; tighten if $e_n<0.15$\\
C10 & $\nu_{\mathrm{rtt}}>0.25$ or reordering span $>0.5$ & Increase padding\\
C7 & $b_n\geq0.80$ and $a_n=$ \textsc{No-Op} & Tighten budgets\\
C8 & $a_n=$ \textsc{Rekey-Now} within 3 decisions of the last evolution & Tighten budgets\\
\hline
\end{tabular}
\end{table}

\subsubsection{Safety Projection \texorpdfstring{$\Pi_F$}{PiF} and Action Semantics}

$\Pi_F$ maps each proposal to an admitted action $a_n^\star$. It scans
Table~\ref{tab:constraints} in order and returns the action of the first
constraint whose trigger holds, or $a_n$ if none does, so mandatory conditions
are checked before the proposal and override it. \textsc{Switch-Mode} requests a
GCM/GCM-SIV change and opens a new epoch through~\eqref{eq:key-evolve}. Both $E$
in~\eqref{eq:shaping} and the C8 guard leave it out, so the reward can credit a
low-risk \textsc{Switch-Mode} that does rotate the key. We regard this as an
implementation defect. \textsc{Increase-Padding} pads to a 256-byte bucket.
\textsc{Escalate-Handshake} runs a classical placeholder handshake and evolves the
epoch; since no ML-KEM backend is integrated, it is an escalation interface and
makes no post-quantum claim. The non-adaptive baselines propose \textsc{No-Op}
except on their schedule and skip C2, C10 and C7, but keep the hard floors.

\subsection{Security Arguments}
\label{sec:security}

The arguments cover the cryptographic layer and the action-gating interface. They
say nothing about detecting telemetry manipulation. \rev{We write $\mathcal{D}$
for an adversary, $\lambda=256$ for the security parameter, and call a function
negligible if it vanishes faster than any inverse polynomial in $\lambda$.}
Claims~\ref{thm:conf-int} and~\ref{thm:audit} are proof sketches under
Definitions~\ref{def:mea} and~\ref{def:fi}; they are not machine-checked.

\begin{definition}[Multi-Epoch AEAD Security]
\label{def:mea}
In game $\mathsf{MEAE}^{\mathrm{b}}_{\mathcal{D}}$ over
\eqref{eq:key-derive-enc}--\eqref{eq:aead}, the challenger samples a bit
$\mathrm{b}$, $M_0\leftarrow\{0,1\}^{256}$ and $s$, and gives $\mathcal{D}$ three
oracles. $\mathcal{O}_{\mathrm{enc}}(P_0,P_1,\mathit{ad})$, for $|P_0|=|P_1|$,
encrypts $P_{\mathrm{b}}$ under the current $K_t$ with the next nonce
of~\eqref{eq:nonce}. $\mathcal{O}_{\mathrm{dec}}(C,T,N,\mathit{ad})$ returns the
plaintext or $\bot$ for any tuple not output by $\mathcal{O}_{\mathrm{enc}}$.
$\mathcal{O}_{\mathrm{evolve}}(c)$ applies~\eqref{eq:key-evolve} with
adversary-chosen $c$ and challenger-sampled $R_t$. $\mathcal{D}$ is probabilistic
polynomial-time, makes at most $q_{\mathrm{enc}},q_{\mathrm{dec}},T$ queries to the
three oracles, never sees $M_t$, $K_t$ or $R_t$, and outputs a guess
$\mathrm{b}'$. Its advantages are
$\mathrm{Adv}^{\mathrm{ind}}_{\mathcal{D}}=|\Pr[\mathrm{b}'=\mathrm{b}]-\tfrac12|$
and $\mathrm{Adv}^{\mathrm{ctxt}}_{\mathcal{D}}=\Pr[\mathcal{O}_{\mathrm{dec}}
\text{ returns a value}\neq\bot]$. Choosing \emph{when} epochs advance and the
value of $c$ is exactly what a fully manipulated policy would give the adversary.
\end{definition}

\vspace{2pt}\noindent \refstepcounter{claimcounter}\label{thm:conf-int}%
\textbf{Claim~\theclaimcounter} (Confidentiality and Integrity).
\textit{If the AEAD scheme is IND-CPA and INT-CTXT secure and HMAC-SHA-256 is a
dual PRF, so that HKDF is a PRF when keyed through its input keying material,
then both advantages of Definition~\ref{def:mea} are negligible, provided nonce
uniqueness holds (Proposition~\ref{prop:nonce}) and the policy never influences
$R_t$.}

\noindent\textit{Proof sketch.} Hybrid $\mathsf{H}_t$ replaces $M_0,\dots,M_t$ and
their derived keys by independent uniform strings. $M_{t+1}$ is HKDF keyed by an
input that contains $M_t$ and the uniform $R_t$, so $\mathsf{H}_t$ and
$\mathsf{H}_{t+1}$ differ by the PRF advantage of a reduction $\mathcal{B}$; $c$
enters only as a public input and cannot bias the output. In $\mathsf{H}_T$ every
epoch has an independent uniform key and, by~\eqref{eq:nonce}, a disjoint nonce
space, so $\mathcal{D}$ plays $T{+}1$ independent AEAD games. IND-CPA and
INT-CTXT together give security with a decryption oracle, hence
\[
\mathrm{Adv}^{\mathrm{ind}}_{\mathcal{D}},\mathrm{Adv}^{\mathrm{ctxt}}_{\mathcal{D}}
\le \sum_{t=0}^{T}\mathrm{Adv}^{\mathrm{aead}}_{\mathcal{D}_t}
+ 2(T{+}1)\,\mathrm{Adv}^{\mathrm{prf}}_{\mathcal{B}}(\mathrm{HKDF}),
\]
where $\mathcal{D}_t$ simulates all other epochs itself. Both terms are negligible
by assumption. The policy fixes only $T$ and the $c$ values, and the game already
hands both to the adversary.

\begin{definition}[Anchored Forward Integrity]
\label{def:fi}
Let $L$ be the true log and let verifier $V$ hold, for every epoch, the seed
$u_{t,0}$ and $A_t$, plus the most recent retained digest $q_p$ at log position
$p$. In game $\mathsf{FI}_{\mathcal{D}}$, $\mathcal{D}$ observes $L$ as it is
written and, at a position $(t^\star,j^\star)$ of its choice, corrupts the device
and obtains its entire live state $(u_{t^\star,j^\star},q^{-},M_{t^\star},K_{t^\star},
A_{t^\star})$; earlier ladder states are already erased. $\mathcal{D}$ wins if it
outputs $L'\neq L$ that $V$ accepts and that differs from $L$ at some record before
$(t^\star,j^\star)$ and at or before $p$. Truncation after $p$ is excluded; how
often it is detected in practice is reported in Sec.~\ref{sec:forensic-results}.
\end{definition}

\vspace{2pt}\noindent \refstepcounter{claimcounter}\label{thm:audit}%
\textbf{Claim~\theclaimcounter} (Forward Integrity of Anchored Audit Records).
\textit{If SHA-256 is one-way and collision-resistant and HMAC-SHA-256 is a PRF,
$\Pr[\mathcal{D}\text{ wins }\mathsf{FI}_{\mathcal{D}}]$ is negligible.}

\noindent\textit{Proof sketch.} A record $(t,j)$ before the corruption point is
authenticated by $k_{t,j}$, which is derived from $u_{t,j}$. Within the same epoch,
recovering $u_{t,j}$ from $u_{t^\star,j^\star}$ means
inverting~\eqref{eq:audit-ladder}; seeds of earlier epochs are independent of the
captured state. Without $k_{t,j}$, producing a valid $\tau_{t,j}$ on a new digest
yields a PRF distinguisher for HMAC. If the adversary keeps the tags and changes
content instead, $q_{t,j}$ changes unless SHA-256 collides, and the change
propagates through~\eqref{eq:audit-digest} to $q_p$, which $V$ holds. Every
winning $L'$ therefore gives a one-wayness, collision or PRF break.

\vspace{2pt}
The co-signer runs in-process on the sending device. Claim~\ref{thm:audit}
therefore covers compromise \emph{after} the verifier has retained the epoch seed,
not compromise during logging.

\begin{proposition}[Nonce Uniqueness]
\label{prop:nonce}
ACAT never encrypts two records under the same (key, nonce) pair: within an epoch
the counter in~\eqref{eq:nonce} is strictly monotone, across epochs the prefix
changes, and the per-key record limit $K_{\max}=10^6\ll2^{64}$ forces rotation
before the counter wraps.
\end{proposition}

\section{Results and Discussion}
\label{sec:results}

\subsection{Experimental Setup}
\label{sec:experiment-setup}

Seeded simulation campaigns exercise the cryptographic core, $\Pi_F$ and the
policy under an abstract network model in which a decision accompanies one
encrypted record rather than a wall-clock interval. A two-machine functional test
runs the sender on an NVIDIA Jetson Orin Nano and the receiver on a GCS laptop. It
checks the data path across hosts and reports per-frame costs; it is not a
throughput benchmark. We compare four policies: constraints only (bandit
disabled, every proposal \textsc{No-Op}), LinUCB\,$+\,\Pi_F$, fixed-periodic and
always-rekey. The last two ignore telemetry, so any rekey they issue after onset
is coincidental. The energy proxy is $\sum_n\ell(a_n^\star)$; it is dimensionless
and used only for relative comparison. Mean time to response (MTTR) is the mean,
over answered attack scenarios, of the number of decisions from onset to the
first action in $\mathcal{S}=\{$\textsc{Rekey-Now}, \textsc{Escalate-Handshake},
\textsc{Tighten-Budgets}$\}$.

\begin{figure}[!tbp]
\centering
\includegraphics[width=0.46\columnwidth]{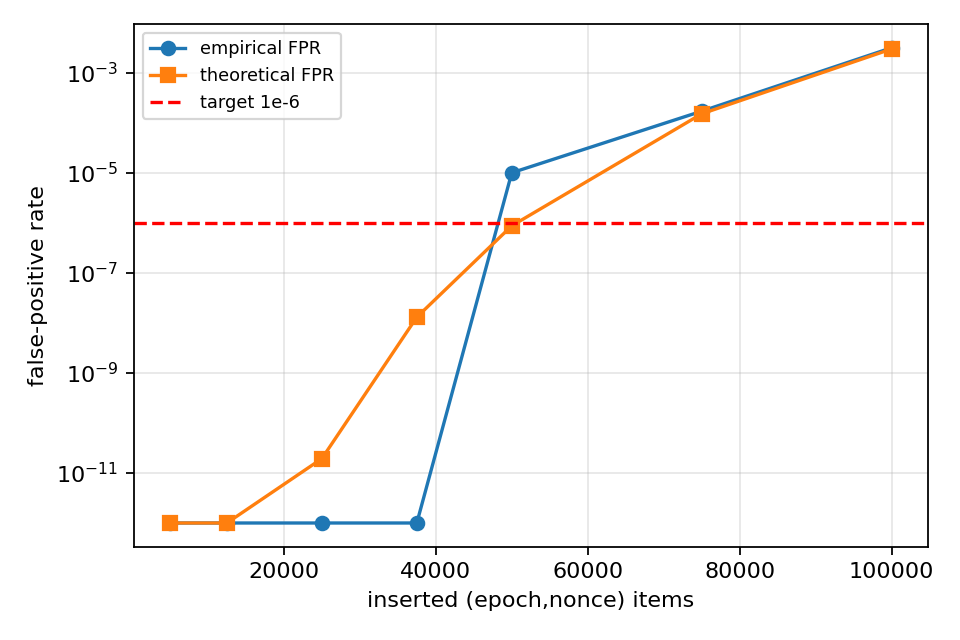}\hfill
\includegraphics[width=0.46\columnwidth]{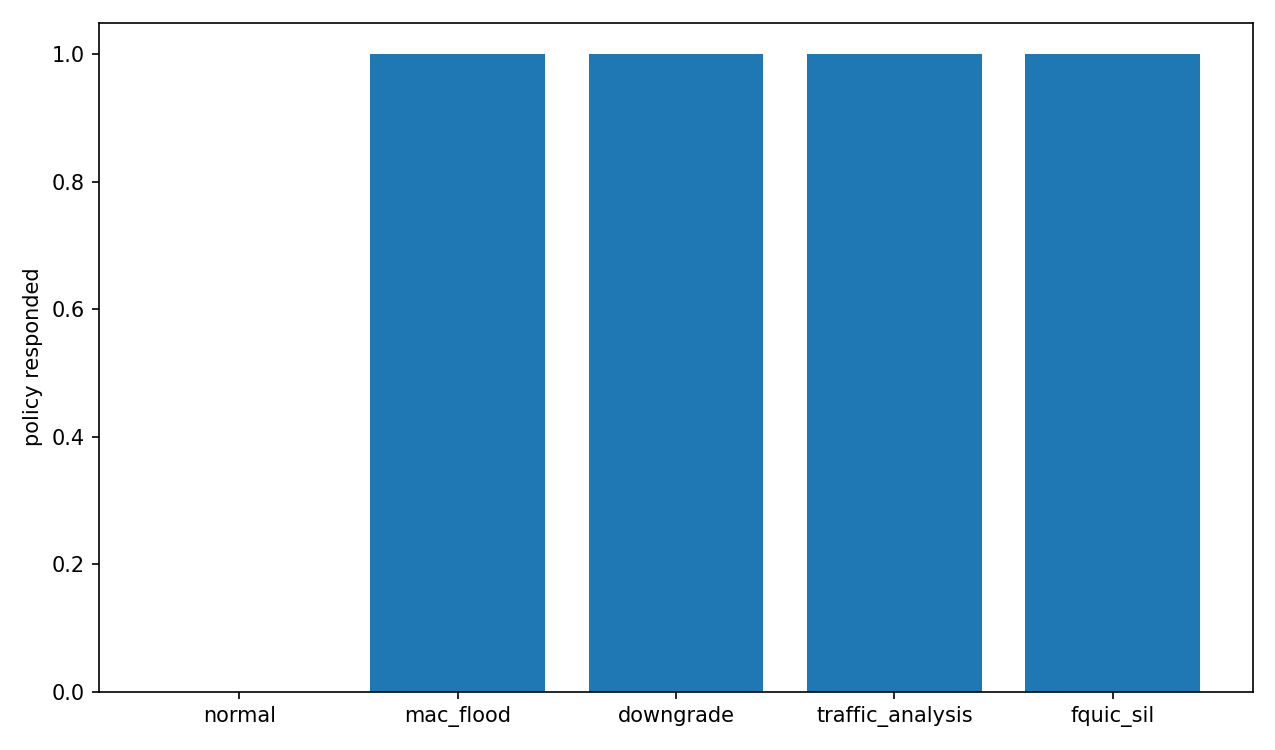}
\caption{Deterministic detection. Left: Bloom-filter false-positive rate versus
insertions ($10^5$ queries per point); the analytical estimate is
$8.7\times10^{-7}$ at 50{,}000 insertions, where one false positive was observed.
Right: policy response to injected metrics; clean traffic triggers no
constraint.}
\label{fig:replay}
\end{figure}

\subsection{Implementation Checks and Deterministic Detection}
\label{sec:property-checks}

Thirteen deterministic checks passed. They cover nonce uniqueness,
forward-integrity auditing, ladder behavior, anchoring, two-epoch replay
rejection, action routing, Bloom sizing, budget tightening and downgrade
detection; none tests learned behavior. Same- and previous-epoch replays were
rejected, and every bit-corrupted ciphertext failed decryption while legitimate
traffic was accepted (TPR~$=1.0$, FPR~$=0.0$). The Bloom false-positive rate
(Fig.~\ref{fig:replay}) was zero up to 37{,}500 insertions, $1\times10^{-5}$ at the
50{,}000 design point and $3.15\times10^{-3}$ at 100{,}000, with no false
negatives. The gap at the design point is sampling noise: at
$8.7\times10^{-7}$, $10^{5}$ queries are expected to produce $0.087$ false
positives, so seeing at least one has probability $0.08$. At 75{,}000 and
100{,}000 insertions, where $10^{5}$ queries are enough to resolve the rate, the
empirical and analytical values agree within 13\%.

\subsection{Constraint Response to Injected Threats}
\label{sec:injected-threats}

When injected telemetry crossed a hard threshold, the matching constraint fired
in all 20 runs per scenario, on the first decision after onset: MAC flooding
tripped C3, downgrade C5b and key exhaustion C1. C5b fired at a composite risk of
$0.47$, below $\tau=0.70$, so here the binary constraint caught what the aggregate
score would have missed.

\subsection{Standard Scenario Campaign}
\label{sec:standard-campaign}

Audit verification passed in all 21 runs over seven seeded scenarios. On benign
cruise neither constraint-guided variant rotated the epoch, while always-rekey
rotated it 200 times. Across all scenarios constraints-only used 172 rotations
and always-rekey 1{,}360, an 87.4\% reduction. Per scenario the constraints-only
counts were 0, 0, 40, 20, 1, 60 and 51 for benign cruise, RF degradation, MAC
flood, replay burst, transcript downgrade, key exhaustion and mixed mission. The
saving comes from the constraint layer. LinUCB used 216 in total; all 44 extra
rotations occurred under RF degradation, and 40 of them were
\textsc{Switch-Mode}.

\begin{table}[!tbp]
\caption{Gradual campaign: eight scenarios, six with attacks. Evol.\ counts all
epoch rotations (rekey, switch, escalate); Det.\ is attacks answered by an action in
$\mathcal{S}$ at or after onset; MTTR in decisions}
\label{tab:gradual}
\centering
\footnotesize
\setlength{\tabcolsep}{3pt}
\renewcommand{\arraystretch}{1.05}
\begin{tabular}{@{}lcccccc@{}}
\hline
\textbf{Baseline} & \textbf{FP} & \textbf{Rekey} & \textbf{Evol.} & \textbf{Det.} & \textbf{MTTR} & \textbf{E-proxy}\\
\hline
Constraints only    & 0   & 135     & 135     & 3/6   & 35.0 & 21.9\\
LinUCB\,$+\,\Pi_F$  & 107 & 192     & 360     & 6/6   & 7.2  & 59.0\\
Fixed periodic      & 15  & 38      & 38      & blind & N/A  & 5.7\\
Always rekey        & 540 & 1{,}260 & 1{,}260 & blind & N/A  & 189.0\\
\hline
\end{tabular}
\end{table}

\subsection{Gradual-Anomaly Campaign and Ablation}
\label{sec:gradual-campaign}

The gradual campaign has eight scenarios with sub-threshold, time-varying
signals, six of them carrying attacks. It tests whether the policy builds on weak
evidence before any hard constraint fires (Table~\ref{tab:gradual}).
Constraints-only raised no false positives but answered only three of six attacks,
after a mean 35.0 decisions. LinUCB\,$+\,\Pi_F$ answered all six in 7.2 decisions,
with 107 false positives. Its rotation cost was 360 (192 rekeys, 127 switches, 41
escalations) against 135.

\textbf{Onset and false positives.} Each scenario has a ground-truth label
$(\mathrm{atk},n_0)$ set by its generator. The generator multiplies every
anomalous term by the ramp $f(n)=\mathrm{clip}((n-n_0)/\Delta_{\mathrm{r}},0,1)$
with $\Delta_{\mathrm{r}}\in[35,60]$ decisions, so for $n<n_0$ the injected
telemetry equals the benign baseline. A decision is a false positive iff
$a_n^\star\in\mathcal{S}$ and either $\mathrm{atk}=0$ or $n<n_0$. Since pre-onset
telemetry carries no attack signal, a response before onset cannot be early
detection, and lead time is undefined; we report the breakdown instead. Of the
107, 73 occur in the two attack-free scenarios (gradual RF degradation 30, benign
noisy link 43) and 34 before onset (long-duration delayed anomaly 32, mixed weak
anomaly 2). Most of the cost is therefore reaction to benign degradation. By type
there are 94 \textsc{Tighten-Budgets}, 7 \textsc{Rekey-Now} and 6
\textsc{Escalate-Handshake}, the pattern that~\eqref{eq:delta} predicts. If
\textsc{Switch-Mode} and \textsc{Increase-Padding} are counted too, the total is
276, including 52 mode switches in benign scenarios that rotate the key.
Constraints-only records zero under either count.

A stationary-distribution ablation isolates the learner. At mean risk 0.205 both
constraint-guided variants issued 41 rekeys, against 159 for always-rekey, but
LinUCB ended at epoch 100 and constraints-only at 82, the difference coming
mostly from extra mode switches. On stationary telemetry the learner adds
rotations and no measured benefit; its value shows only on non-stationary and
adversarial telemetry.

\begin{table}[!tbp]
\caption{Gradual-campaign sensitivity, one deterministic run per configuration;
baseline 107 FP at 7.2 decisions}
\label{tab:sens}
\centering
\footnotesize
\setlength{\tabcolsep}{3pt}
\renewcommand{\arraystretch}{1.05}
\begin{tabular}{@{}lcccc@{}}
\hline
\textbf{Perturbation family} & $n$ & \textbf{Det.} & \textbf{FP range} & \textbf{MTTR range}\\
\hline
Single weight $\pm25\%$      & 20 & 6/6 & 73--111 & 6.7--9.2\\
Joint weights (Dirichlet)    & 20 & 6/6 & 72--128 & 4.3--11.8\\
Single shaping $\pm50\%$     & 10 & 6/6 & 64--149 & 0.8--14.2\\
Joint shaping $\times[0.5,1.5]$ & 30 & 6/6 & 64--145 & 1.3--13.7\\
Reward weights~\eqref{eq:reward} & 9 & 6/6 & 95--141 & 6.2--7.3\\
\hline
\textbf{All, with baseline}  & \textbf{90} & \textbf{6/6} & \textbf{64--149} & \textbf{0.8--14.2}\\
\hline
\end{tabular}
\end{table}

\begin{table}[!tbp]
\caption{Closed-loop sub-threshold adversaries, 150 decisions, ten seeds, mean
$\pm$ s.d. Unans.\ counts decisions with $\sigma_n>0.5$ and no rekey or escalation
in the preceding ten; C = constraints only, L = LinUCB\,$+\,\Pi_F$}
\label{tab:adv}
\centering
\footnotesize
\setlength{\tabcolsep}{3pt}
\renewcommand{\arraystretch}{1.05}
\begin{tabular}{@{}lccc@{}}
\hline
\textbf{Adversary} & \textbf{Rekeys C/L} & $\bar{\sigma}$ \textbf{C/L} & \textbf{Unans.\ C/L}\\
\hline
Hug, white-box & 0 / $30.3\pm1.1$ & 0.588 / 0.588 & $137.5\pm0.5$ / $0.0\pm0.0$\\
Hug, black-box & 0 / $8.1\pm0.8$  & 0.577 / 0.302 & $131.6\pm0.8$ / $0.1\pm0.3$\\
Rekey infl.    & 0 / $6.0\pm0.0$  & 0.144 / 0.144 & 0 / 0\\
\hline
\end{tabular}
\end{table}

\begin{revblock}
\subsection{Hyperparameter Sensitivity and Held-Out Evaluation}
\label{sec:sens}

\rev{The ten risk weights of~\eqref{eq:risk} and the constants
of~\eqref{eq:reward}--\eqref{eq:shaping} were tuned one at a time on the seven
standard scenarios. A change was kept if benign cruise still had zero rotations
and every attacked scenario was still detected. The values were then frozen
before the gradual, sensitivity and adversarial campaigns, so overfitting to the
evaluation scenarios is a fair concern.} We re-ran the gradual campaign under 89
perturbed configurations plus the baseline (Table~\ref{tab:sens}): each weight
$\pm25\%$ on its own; 20 Dirichlet weight vectors with concentration proportional
to the baseline shares; each shaping constant $\pm50\%$ on its own; 30 joint
shaping draws with every constant scaled uniformly in $[0.5,1.5]$; and the nine
combinations of latency weight $\{0.1,0.2,0.4\}$ with energy weight
$\{0.025,0.05,0.1\}$.

Detection was six of six in all 90 runs, so it does not depend on the exact values
chosen. Costs do move: false positives range from 64 to 149 and response time
from 0.8 to 14.2 decisions. The constant with the largest effect is the $+0.10$
credit for not changing the epoch at low risk. Halving it gives 0.8 decisions and
149 false positives; raising it by 50\% gives 14.2 and 64. Among the weights,
$w_1$ (MAC failures) matters most: $-25\%$ cuts false positives to 73 with full
detection, while each of the other nine shifts them by at most 21. The latency
and energy weights have the smallest effect.

To separate tuning from evaluation, we regenerated the campaign with unseen
onsets, ramp rates, amplitudes and lengths, and re-ran it with all weights frozen.
LinUCB\,$+\,\Pi_F$ then detected five of six attacks in 10.8 decisions, with 160
false positives, which is above the swept range. Constraints-only detected one of
six, with no false positives, in 32.0. The ordering holds, but neither set of
numbers carries over unchanged, so the tuned figures above should be read as
in-distribution results.

The C2 trigger $\tau$ and the exploration coefficient $\alpha$ are operating
points, and we swept them separately. Over $\tau\in\{0.60,\dots,0.80\}$ the two
layers respond in opposite ways. The learned policy keeps six of six, 107 false
positives and 7.2 decisions at every $\tau$, because it acts before C2 fires; only
its rekey count changes, falling from 286 to 104. The constraint layer depends
entirely on $\tau$: four of six at $\tau\le0.65$, three at $0.70$, and none at
$\tau\ge0.75$. A threshold that stays quiet on benign traffic is too loose for
sub-threshold attacks, and the learned layer fills that gap. Over
$\alpha\in\{0.10,\dots,2.00\}$ detection stays at six of six, while false
positives rise steadily (17, 60, 107, 148, 175) and mean response time falls
(15.3, 12.5, 7.2, 1.2, 0.8 decisions), as the estimate
following~\eqref{eq:delta} predicts. The figure of 107 is thus one operating
point. At $\alpha=0.10$ the policy detects all six attacks with 17 false positives
in 15.3 decisions, compared with three of six in 35.0 for constraints alone, and a
deployment should prefer that end of the curve.
\end{revblock}

\begin{revblock}
\subsection{Closed-Loop Adaptive Adversary}
\label{sec:adv}

ACAT is motivated by an adversary who shapes the telemetry the policy reads,
whereas the campaigns above cross fixed thresholds. We therefore added three
closed-loop adversaries that observe ACAT at every decision and never trip a
binary constraint: $\rho_{\mathrm{mac}}<0.15$, $f_{\mathrm{auth}}<10$, $h_n<3$, and
no downgrade, replay or transport signal. They act only on the soft risk surface
for 150 decisions, repeated over ten seeds with $\pm5\%$ per-decision jitter on
the injected values (Table~\ref{tab:adv}).

The white-box hugger reads $\sigma_n$ and uses a proportional controller to push
it toward $[0.68,0.70)$. Because it must stay below C3 and C4, it peaks at 0.613
and never reaches that band. It still defeats the constraint layer: risk stays
above 0.5 and goes unanswered on almost every decision. The bandit closes that
gap. The black-box variant sees only whether a protective action fired, and it is
suppressed further, with mean achieved risk dropping from 0.577 to 0.302. This is
the strongest case for the learned component, and it lies in the regime the hard
constraints were not built for.

The rekey-inflation adversary steers toward the $\sigma>0.6$ band that earns
$+0.35$ in~\eqref{eq:shaping}. Under LinUCB it obtained 6 rekeys in 150 decisions,
the same in every seed, against 0 under constraints alone and 150 under
always-rekey. With $\rho_{\mathrm{mac}}$ held below C3 and no other admissible
signal large enough, composite risk peaked at $0.434$ in every seed. For this
adversary the bonus band is out of reach, so the six rekeys come from exploration,
not reward manipulation; C8 bounds the rate in any case. Three adversary families
over ten seeds do not show robustness against an adversary who can read
$\hat{\boldsymbol{\theta}}_a$.
\end{revblock}

\begin{table}[!tbp]
\caption{Feature comparison. AR = adaptive rekeying, FS = forward secrecy, AL =
audit logging, RA = risk awareness, FA = forensic accountability, NMR =
nonce-misuse resistance, RP = replay protection}
\label{tab:sota}
\centering
\footnotesize
\setlength{\tabcolsep}{3pt}
\renewcommand{\arraystretch}{1.05}
\begin{tabular}{@{}lccccccc@{}}
\hline
\textbf{System} & \textbf{AR} & \textbf{FS} & \textbf{AL} & \textbf{RA} & \textbf{FA} & \textbf{NMR} & \textbf{RP}\\
\hline
DTLS 1.3~\cite{dtls13} & \ding{55} & \checkmark & \ding{55} & \ding{55} & \ding{55} & \ding{55} & \checkmark\\
RFC 5424~\cite{syslog} & \ding{55} & \ding{55} & \checkmark & \ding{55} & \ding{55} & \ding{55} & \ding{55}\\
IKEv2+MOBIKE~\cite{mobike} & \ding{55} & \checkmark & \ding{55} & \ding{55} & \ding{55} & \ding{55} & \checkmark\\
TESLA~\cite{tesla} & \ding{55} & $\checkmark^{\dagger}$ & \ding{55} & \ding{55} & \ding{55} & \ding{55} & \checkmark\\
ACAT (ours)  & \checkmark & $\checkmark^{\ast}$ & \checkmark & \checkmark & $\checkmark^{\ast}$ & $\checkmark^{\ddagger}$ & \checkmark\\
\hline
\end{tabular}
\\[2pt]
$^{\dagger}$Delayed, via time-delayed key disclosure.
$^{\ast}$Epoch-ratchet forward secrecy contingent on erasure, not
handshake-derived. $^{\ddagger}$GCM-SIV configuration; the GCM fallback relies on
nonce discipline.
\end{table}

\subsection{Forensic Verifiability}
\label{sec:forensic-results}

In 400 randomized trials on 60-record logs, metadata modification was detected in
108 of 108 cases and record-hash modification in 152 of 152, since either change
alters a digest in~\eqref{eq:audit-digest} and invalidates the audit state that
follows. Tail truncation without a remote anchor was detected in none of 140
trials, because the retained prefix of the local chain is still internally
consistent. This is the case Definition~\ref{def:fi} excludes; catching it needs
a remotely retained anchor.

\subsection{Computational Overhead}
\label{sec:overhead}

All timings are for the Python prototype. Encrypting and auditing one record took
169.2--200.7~$\mu$s for 64~B--4~KB payloads, against 3.6--11.0~$\mu$s for raw
AEAD, so building the audit record costs far more than the cipher. Policy
decisions took 351.1~$\mu$s on average (95th percentile 368.3~$\mu$s).
Verification time grows from 429.7~$\mu$s for 10 records to 817.7~ms for 1{,}000,
because the prototype verifier walks the whole chain again; an incremental
verifier would avoid this.

\subsection{Two-Machine Functional Validation}
\label{sec:hw}

Three 60-s runs sent telemetry frames at 19.2 frames/s from a Jetson Orin Nano to
a GCS laptop over a local bench link. Both endpoints started in epoch zero from
the same provisioned secret, using AES-256-GCM-SIV. The runs were a clean run
(1{,}149 frames), a replay run (1{,}147) and a tamper run (1{,}153) in which one
tag byte of every tenth frame was flipped before transmission. In the tamper run
the receiver accepted all 1{,}038 clean frames and rejected all 115 corrupted
ones at authenticated decryption, logging each rejection as an audit event. On
the Jetson the full per-frame path (policy decision, $\Pi_F$, AEAD and audit
record) took a median of 1.17--1.28~ms (95th percentile 1.76--2.26~ms) across the
three runs, with mean process CPU load of 3.7--4.2\% and at most 49.6~MB resident
memory. Decryption on the laptop took a median of 0.31~ms (95th percentile
0.47~ms).

The three sender logs (1{,}150, 1{,}148 and 1{,}154 records) and the tamper-run
receiver log (1{,}154 records) all passed offline verification of the hash chain
and MAC ladder. Modifying, deleting or reordering a single record made
verification fail in all 12 negative tests across the four logs. The policy and
$\Pi_F$ ran on each of the 3{,}449 frames, but on benign bench traffic they
admitted only \textsc{No-Op}, no constraint fired, and every run stayed in epoch
zero. Receiver output for the replay run was not kept, so replay rejection is
shown only in simulation (Sec.~\ref{sec:property-checks}).

\subsection{Comparison and Limitations}
\label{sec:limitations}

Of the systems in Table~\ref{tab:sota}, only ACAT combines risk-adaptive
rekeying, per-record audit logging, forensic accountability, nonce-misuse
resistance and replay protection. It is also the least ready for deployment.
Anomaly signals are injected, so the decision counts are not field measurements.

\rev{Cross-host rekeying is not implemented, because~\eqref{eq:key-evolve} mixes
in device-local $R_t$, which the receiver cannot reproduce. A deployable variant
would replace $R_t$ with a secret known to both endpoints, for instance a key
encapsulation carried in an epoch-transition record authenticated under $K_t$,
with the previous-epoch replay window absorbing records still in flight. We have
not built or evaluated it. Key exchange is a single-host P-256 ECDH test, not a
deployed identity system. Constraint firing and learned behavior were evaluated
only in simulation. On hardware, $\Pi_F$ and the policy ran on every frame but
admitted only \textsc{No-Op}, so constraint responses, adversarial telemetry and
rekey synchronization were not exercised there.}

The conclusion is accordingly narrow. $\Pi_F$ enforces the implemented
constraints deterministically. LinUCB improves response to gradual anomalies and
closes the sub-threshold gap left by the constraint layer, at a false-positive
cost that can be tuned, and none of the cryptographic arguments depend on it.

\section{Conclusion and Future Work}
\label{sec:conc}

ACAT makes UAV key management respond to threats without making cryptographic
security depend on a learned policy. A deterministic constraint layer enforces
the mandatory actions, LinUCB acts only inside the admissible space, and
confidentiality, integrity and audit forward integrity rest on the AEAD, HKDF and
verifier assumptions, stated as explicit games. The constraint layer alone used
87.4\% fewer rotations than always-rekey and none on benign cruise. The bandit
raised gradual-attack detection from three to six of six, kept six of six across
90 sensitivity configurations, kept the ordering on held-out scenarios, and
answered a sub-threshold adversary that the constraint layer left unanswered on
137.5 of 150 decisions. Its false-positive cost comes from the reward being nearly
indifferent at low risk, and it drops to 17 at $\alpha=0.10$. The Jetson-GCS test
validated the single-epoch data path, corrupted-frame rejection and offline audit
verification. It did not test a live handshake, cross-machine rekeying,
constraint firing or adversarial telemetry on hardware. Future work follows from
these limits: measured energy on UAV-class hardware, an incremental verifier, an
out-of-process co-signer, authenticated cross-machine rekeying, adversaries that
can read the learned parameters, corrected \textsc{Switch-Mode} accounting, and an
ML-KEM backend so that escalation carries a post-quantum guarantee.

\bibliographystyle{IEEEtran}
\bibliography{references}

\end{document}